\documentclass[onecolumn, 10pt, amsmath, amssymb, aps, prd]{revtex4-2}
\usepackage{hyperref}
\usepackage{slashed}
\usepackage{color}
\usepackage{graphicx}
\usepackage[export]{adjustbox}
\graphicspath{{figures/}}
\allowdisplaybreaks[1]
\usepackage{multirow}
\usepackage{mathtools}

\begin{document}
\title{Description of baryons in the mean-field model of QCD vacuum}
\author{Vladimir Voronin}
\email{voronin@theor.jinr.ru}
\affiliation{Joint Institute for Nuclear Research, 141980 Dubna, Moscow Region, Russia}
\begin{abstract}
We identify collective three-particle excitations in a mean field representing a random ensemble of Abelian (anti-)self-dual gluon fields. The solutions for ground-state baryon octet and corresponding masses are found in ladder approximation using the parameters extracted from meson spectrum. The confinement provided by the vacuum ensures that resulting baryons do not decay into free quarks.
\end{abstract}
\maketitle
\mathtoolsset{showonlyrefs=true,showmanualtags=true}

\section{Introduction}
Baryons are essentially three-quark bound states, so their structure is determined by low-energy QCD. It is therefore of particular interest how confined quarks and gluons ultimately form a hadron. We follow the point of view that confinement is incorporated into analytical structure of quark and gluon propagators, which are ultimately determined by the vacuum of QCD.

The mean-field model of confinement, chiral symmetry breaking and hadronization developed in Refs.~\cite{Efimov:1995uz,Burdanov:1996uw,Kalloniatis:2003sa,Nedelko:2016gdk} attributes key features of low-energy QCD to the vacuum dominated by almost everywhere homogeneous Abelian (anti-)self-dual fields. A remarkable property of this vacuum is that color-charged states do not appear as asymptotic states, while corresponding propagators are entire functions in complex momentum plane~\cite{Leutwyler:1980ev}. Unlike quarks and gluons, hadrons are colorless states, hence confining properties of the vacuum allow them to propagate and appear as particles. The effective action for mesons can be found in closed form and applied to phenomenology of hadrons at low energy~\cite{Efimov:1995uz,Burdanov:1996uw,Nedelko:2016gdk,Voronin:2024ngw}. The most notable consequence of analytic confinement for mesons is Regge behavior of their masses~\cite{Efimov:1995uz,Efimov:2001ng}, the feature commonly put forward as an argument in favor of linear quark-antiquark potential. The present study amends the framework by describing baryons as collective three-particle excitations in random ensemble of confining gluon fields.

A common method to solve relativistic three-body bound state problem employs the covariant Faddeev equation (see e.g. Refs.~\cite{Faddeev:1960su,Taylor:1966zza,Eichmann:2009qa}), but the background field makes this formalism not applicable directly. For example, there is no translation invariance of propagators, and so the momentum is not strictly defined. Therefore it cannot be used for classification of Poincar{\'e} group representations corresponding to baryons as in e.g. Refs.~\cite{Boehm:1976ya,Loring:2001kv,Carimalo:1993}. Here we employ a different but related technique to solve integral equation for bound states. Namely, the relevant operators are evaluated in some orthogonal basis, which reduces the homogeneous equation for the bound state to an ordinary matrix eigenvalue problem. This allows to perform averaging over configurations of the mean field, and the solutions are naturally expressed in the form of nonlocal baryon currents.
As a consequence of analyticity, integration over spatial coordinates can be performed in Euclidean space, and the result can then be continued to Minkowski space, while quark production threshold does not appear (see also the discussion in Ref.~\cite{Ahlig:2000qu}). This procedure maintains relativistic covariance throughout, that is no particular coordinate frame has to be specified.

\section{Description of the model\label{section_domain_model}}
In this section, we briefly present the ingredients that are needed for solving the bound-state problem in Sec.~\ref{section_bound-state_formalism}, while the detailed description can be found in Refs.~\cite{Efimov:1995uz,Burdanov:1996uw,Kalloniatis:2003sa}. The vacuum in Euclidean space is modeled by external homogeneous Abelian (anti-)self-dual gluon field
\begin{equation}
B_\mu^a=-\frac{1}{2}n^aB_{\mu\nu}x_\nu,\quad B_{\mu\nu}=\pm\frac{1}{2}\varepsilon_{\mu\nu\alpha\beta}B_{\alpha\beta},\quad B_{\mu\nu} B_{\mu\nu}=4B^2=\frac{16}{3}\Lambda^4,
\end{equation}
for which the chose the symmetric gauge, and $n^a$ is unit vector which can be parametrized as~\cite{Kalloniatis:2003sa}
\begin{equation}
n^a=\delta^{a3}\cos\xi+\delta^{a8}\sin\xi,\quad \xi=\frac{\pi}{6},\frac{\pi}{2},\frac{5\pi}{6},\dots
\end{equation}
The randomness of the vacuum ensemble is restored by averaging over directions of vector $n$, over self-dual and anti-self dual configurations, and over directions of (anti-)self-dual field tensor using generating formula
\begin{equation}
\label{averaging_generating_formula}
\langle\exp(if_{\mu\nu}J_{\mu\nu})\rangle=\frac{\sin\sqrt{2\left(J_{\mu\nu}J_{\mu\nu}\pm J_{\mu\nu}\widetilde{J}_{\mu\nu}\right)}}{\sqrt{2\left(J_{\mu\nu}J_{\mu\nu}\pm J_{\mu\nu}\widetilde{J}_{\mu\nu}\right)}},\quad f_{\mu\alpha}f_{\nu\alpha}=\delta_{\mu\nu},
\end{equation}
where $f_{\mu\nu}$ is a normalized (anti-)self-dual tensor, and $J_{\mu\nu}$ is an arbitrary anti-symmetric tensor. Since the baryon momentum is the only independent kinematical vector in the bound-state propagator, the formula~\eqref{averaging_generating_formula} yields 
\begin{equation}
\label{averaging_over_directions}
\langle 1 \rangle = 1, \langle f_{\alpha\beta}\rangle = 0,
\langle f_{\rho\eta} f_{\alpha\beta}\rangle = \frac{1}{3} \left( \delta_{\alpha\rho} \delta_{\beta\eta} - \delta_{\alpha\eta}\delta_{\beta\rho}\pm \varepsilon_{\alpha\beta\rho\eta}\right),\dots
\end{equation}

The ansatz for gluon propagator in Feynman gauge is motivated by perturbative propagator in homogeneous Abelian (anti-)self-dual field~\cite{Efimov:1995uz} and chosen as
\begin{equation}
\label{gluon_propagator}
\begin{split}
G_{\alpha\beta}(x,y)&=\frac{\delta_{\alpha\beta}}{4\pi^2(x-y)^2}\exp\left[-\frac{i}{2}x_\mu \breve{B}_{\mu\nu}y_\nu -\frac{\Lambda^2}{4}(x-y)^2\right]
\\&=\delta_{\alpha\beta}\exp\left[-\frac{i}{2}x_\mu \breve{B}_{\mu\nu}y_\nu\right]\int \frac{d^4p}{(2\pi)^4}\exp\left[-ip(x-y)\right]\frac{1-\exp\left(-p^2/\Lambda^2\right)}{p^2},
\end{split}
\end{equation}
where $\breve{B}_{\mu\nu}=B_{\mu\nu}^a T^a$, and $T^a$ are $su(3)$ generators in adjoint representation. 
The quark propagator has the form
\begin{equation}
\label{quark_propagator}
\begin{split}
S(x,y)=\exp\left(-\frac{i}2x_\mu \hat{B}_{\mu\nu}y_\nu\right)\int\frac{d^4 p}{(2\pi)^4}\exp\left[ip(x-y)\right]H(p),
\end{split}
\end{equation}
\begin{multline}
H_f(p)=\frac{1}{2\upsilon\Lambda^2} \int_0^1 ds e^{(-p^2/2\upsilon\Lambda^2)s}\left(\frac{1-s}{1+s}\right)^{m_f^2/4\upsilon\Lambda^2}\left[\vphantom{\frac{s}{1-s^2}}p_\alpha\gamma_\alpha\pm is\gamma_5\gamma_\alpha f_{\alpha\beta}p_\beta+\right.\\
\left.\mbox{}+m_f\left(P_\pm+P_\mp\frac{1+s^2}{1-s^2}-\frac{i}{2}\gamma_\alpha f_{\alpha\beta}\gamma_\beta\frac{s}{1-s^2}\right)\right],P_\pm=\frac{1\pm\gamma_5}{2},
\end{multline}
where
\begin{equation}
\hat{B}_{\mu\nu}=\hat{n}B_{\mu\nu}=\frac{\hat{n}}{|\hat{n}|}2v\Lambda^2f_{\mu\nu}, \hat{n}=t^3\cos\xi+t^8\sin\xi,v=\frac{|\hat{n}|}{\sqrt{3}},
\end{equation}
$t^a$ are generators of $su(3)$ in fundamental representation, and anti-Hermitian representation of $\gamma$-matrices is used. Propagator~\eqref{quark_propagator} has the form of a free propagator in Abelian (anti-)self-dual field, but the mass parameter $m$ incorporates the sum of rainbow corrections~\cite{Nedelko:2016gdk,Voronin:2026tbv}. Translation-invariant parts of the propagators are entire functions in finite complex momentum plane, which is manifestation of confinement. At the same time, they behave as free propagators at large Euclidean momenta, which is sufficient for description of low-energy meson phenomena~\cite{Efimov:1995uz,Burdanov:1996uw,Nedelko:2016gdk,Voronin:2024ngw}.

The parameters of the model given in Table~\ref{table_values_of_parameters} were extracted from the masses of light mesons in Ref.~\cite{Nedelko:2016gdk}.
\begin{table}
\begin{tabular}{|c|c|c|c|}
\hline
$m_{u/d}$, MeV&$m_s$, MeV&$\Lambda$, MeV&$\alpha_s$\\
\hline
$145$&$376$&$416$&$0.86$\\
\hline
\end{tabular}
\caption{Parameters of the model. The value of $\alpha_s$ differs from the one given in Ref.~\cite{Nedelko:2016gdk} by a factor of $4$, the other values and properties of mesons remain unchanged. 
\label{table_values_of_parameters}}
\end{table}
Ansatz~\eqref{gluon_propagator} differs from Refs.~\cite{Efimov:1995uz,Nedelko:2016gdk}, but the difference can be absorbed into redefinition of coupling constant $g$ by factor of two if only mesons are considered. The resulting $\alpha_s$ given in Table~\ref{table_values_of_parameters} belongs to the range of values found in Ref.~\cite{Badalian:2001by} within the framework of background perturbation theory.

\section{Bound-state formalism~\label{section_bound-state_formalism}}
\begin{figure}
\includegraphics[scale=1]{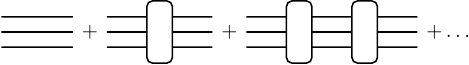}
\caption{The series of diagrams yielding three-quark bound states. Three quark propagators are denoted by $\mathcal{S}$, and boxes represent three-particle-irreducible kernel $\mathcal{K}$.\label{figure_series}}
\end{figure}

Baryons appear as poles in three-particle propagators of the form
\begin{equation}
\mathcal{S}+\mathcal{SKS}+\mathcal{SKSKS}+\dots=\mathcal{S}+\mathcal{S}\left(1-\mathcal{KS}\right)^{-1}\mathcal{KS}=\mathcal{S}+\mathcal{S}\left(\mathcal{K}^{-1}-\mathcal{S}\right)^{-1}\mathcal{S}=\left(\mathcal{S}^{-1}-\mathcal{K}\right)^{-1}
\end{equation}
which is shown in Fig.~\ref{figure_series}.
The series has a pole if there is an eigenvector $\mathcal{KS}$ which satisfies the homogeneous Bethe--Salpeter equation
\begin{equation}
\label{eigenvalue_eq}
\mathcal{KS}|\Psi\rangle=|\Psi\rangle.
\end{equation}
Near the pole at $p^2=M^2$ corresponding to the spin-$\frac{1}{2}$ particle, the series behaves as
\begin{equation}
\label{3-particle_propagator_near_pole}
\mathcal{S}+\mathcal{SKS}+\mathcal{SKSKS}+\dots\sim\sum_{s=\uparrow,\downarrow}\mathcal{S}|\Psi_s\rangle\langle\bar{\Psi}_s|\mathcal{K}+\mathcal{KSK}+\dots|\Psi_s\rangle\langle\bar{\Psi}_s|\mathcal{S}=\sum_{s=\uparrow,\downarrow}\mathcal{S}|\Psi_s\rangle h^2\frac{i\left(\slashed{p}+M\right)}{p^2-M^2+i\varepsilon}\langle\bar{\Psi}_s|\mathcal{S}.
\end{equation}
in momentum representation. The normalization $h$ can be found from relation
\begin{equation}
\left(\mathcal{S}^{-1}-\mathcal{K}\right)^{-1}=\left(\mathcal{S}^{-1}-\mathcal{K}\right)^{-1}\left(\mathcal{S}^{-1}-\mathcal{K}\right)\left(\mathcal{S}^{-1}-\mathcal{K}\right)^{-1}
\end{equation}
combined with Eq.~\eqref{3-particle_propagator_near_pole}, which leads to
\begin{gather}
\left.h^2\frac{\langle \bar{\Psi}_s|\mathcal{S}\left(1-\mathcal{KS}\right)|\Psi_s\rangle}{p^2-M^2}\right|_{p^2\to M^2} =
\frac{1}{2M}.
\end{gather}
Confinement is incorporated into analytical structure of the quark and gluon propagators, whose translation-invariant parts are entire functions in finite complex momentum plane. This allows to find $\mathcal{KS}$ in Euclidean space and then analytically continue it to the physical Minkowski space, and no additional thresholds or singularities appear besides the bound-state pole.

We restrict our consideration to the ladder approximation of $\mathcal{KS}$ given by
\begin{align}
\label{the_operator}
&\langle x_1,x_2,x_3|\mathcal{KS}|y_1,y_2,y_3\rangle\\
&=\delta^{(4)}(x_1-y_1) G_{\mu\nu}^{ab}(x_2-x_3)\ I\otimes t^a\gamma_\mu S(x_2-y_2)\otimes t^b\gamma_\nu S(x_3-y_3)\\
&+\delta^{(4)}(x_2-y_2)G_{\mu\nu}^{ab}(x_1-x_3)\ t^a\gamma_\mu S(x_1-y_1)\otimes I\otimes t^b\gamma_\nu S(x_3-y_3)\\
&+\delta^{(4)}(x_3-y_3)G_{\mu\nu}^{ab}(x_1-x_2)\ t^a\gamma_\mu S(x_1-y_1)\otimes t^b\gamma_\nu S(x_2-y_2)\otimes I,
\end{align}
where $I$ is identity operator. Formula~\eqref{the_operator} approximates binding kernel with contribution of one-gluon exchange. It is known that quarks in anti-color-triplet state are attracted to each other, so Eq.~\eqref{eigenvalue_eq} could potentially have solutions including solitary quarks and diquarks~\cite{Faddeev:1960su}. Confinement dynamically excludes such solutions, so Eq.~\eqref{eigenvalue_eq} becomes analogous to the Faddeev equation. 

There is residual gauge symmetry corresponding to the background field $B$. We are interested in bound states that transform locally, which are separated by the identical transformation involving Wilson lines. Consider equation~\eqref{eigenvalue_eq} in the form
\begin{equation}
\label{eigenvalue_eq_wilson}
\mathcal{W}(x)\mathcal{KS}\mathcal{W}^\dagger(y)\mathcal{W}(y)|\Psi\rangle=\mathcal{W}(x)|\Psi\rangle,
\end{equation}
where
\begin{equation}
\langle x_1,x_2,x_3|\mathcal{W}(x)|y_1,y_2,y_3\rangle
=\left[e^{-\frac{i}{2}x_\mu\hat{B}_{\mu\nu}x_{1\nu}}\otimes e^{-\frac{i}{2}x_\mu\hat{B}_{\mu\nu}x_{2\nu}}\otimes e^{-\frac{i}{2}x_\mu\hat{B}_{\mu\nu}x_{3\nu}}\right]\langle x_1,x_2,x_3|y_1,y_2,y_3\rangle,
\end{equation}
and $x$ is arbitrary. Under gauge transformations $U(x)$ of the background field, the resulting product transforms as
\begin{multline}
\langle x_1,x_2,x_3|\mathcal{W}(x)\mathcal{KS}\mathcal{W}^\dagger(y)|y_1,y_2,y_3\rangle \to\\
\left[U(x)\otimes U(x)\otimes U(x)\right] \langle x_1,x_2,x_3|\mathcal{W}(x)\mathcal{KS}\mathcal{W}^\dagger(y)|y_1,y_2,y_3\rangle \left[U^\dagger(y)\otimes U^\dagger(y)\otimes U^\dagger(y)\right],
\end{multline}
and its eigenvectors also transform locally.

Now we can solve eigenvalue problem~\eqref{eigenvalue_eq} by focusing on baryons with $J^P=\frac{1}{2}^+$ and choosing appropriate basis. In the space of color matrices in the fundamental representation of $su(3)$, we consider colorless states that correspond to $1/\sqrt{6}\ \varepsilon_{ijk}$.
For the spatial part, we perform the change of variables to Jacobi coordinates
\begin{equation}
\label{jacobi_coordinates}
\begin{split}
x_1\to&x-\xi_1\frac{m_2+m_3}{m_1+m_2+m_3},\\
x_2\to&x+\xi_1\frac{m_1}{m_1+m_2+m_3}-\xi_2\frac{m_3}{m_2+m_3},\\
x_3\to&x+\xi_1\frac{m_1}{m_1+m_2+m_3}+\xi_2\frac{m_2}{m_2+m_3},
\end{split}
\end{equation}
where the argument of $\mathcal{W}(x)$ coincides with corresponding center-of-mass coordinate $x$.
Then we insert $\delta$ functions
\begin{equation}
\label{completeness_f}
\begin{split}
\delta^{(4)}(\xi_i-\xi_i')=\frac{1}{r_i^4}\delta^{(4)}\left(\frac{\xi_i}{r_i}-\frac{\xi_i'}{r_i}\right)=\frac{1}{r_i^4}\sum_{\mathcal{Q}}f_{\mathcal{Q}}\left(\frac{\xi_i}{r_i}\right)f'_{\mathcal{Q}}\left(\frac{\xi_i'}{r_i}\right),
\end{split}
\end{equation}
where $r_i$ are arbitrary, and condensed index $\mathcal{Q}$ includes radial and angular quantum numbers.  The functions $f$ and $f'$ are given by
\begin{gather}
\label{basis_functions_spatial}
f_\mathcal{Q}(x)=x^2f'_\mathcal{Q}(x)=\frac{1}{2}\sqrt{\frac{(l+1)2^l}{\pi^2}}\sqrt{\left(\frac{x^2}{4} \right)^l \exp\left(-\frac{x^2}{4} \right) }L_{nl}\left(\frac{x^2}{4} \right)T^{(l)}_{\mu_1\dots\mu_l}(n_x),
\end{gather}
where $L_{nk}$ are normalized Laguerre polynomials
\begin{equation}
\label{Laguerre_orthogonality}
\int_0^\infty dx \exp(-x) x^k  L_{nk}(x)L_{mk}(x)=\delta_{nm}.
\end{equation}
The angular part is given by  the irreducible tensors of the Euclidean rotation 
group $T^{(l)}_{\mu_1\dots\mu_l}$ which obey the relations  (see e.g. Ref.~\cite{Ehrentraut:1998})
\begin{eqnarray}
&&\int\frac{d\Omega}{2\pi^2}T^{(l)}_{\mu_1\dots \mu_l}(n_x) T^{(k)}_{\nu_1\dots \nu_k}(n_{y}) =\frac{1}{2^l(l+1)}\delta^{lk}\Delta^{(l)}_{\mu_1\dots\mu_l,\nu_1\dots\nu_l},
\label{irreducible_tensor_orthogonality}\\
&&T^{(l)}_{\mu_1\dots\mu\dots\nu\dots\mu_l}(n_x)=T^{(l)}_{\mu_1\dots\nu\dots\mu\dots\mu_l}(n_x),
\ T^{l}_{\mu\mu\dots\mu_l}(n_x)=0,
\nonumber\\
&&T^{(l)}_{\mu_1\dots\mu_l}(n_x)T^{(l)}_{\mu_1\dots\mu_l}(n_y)=\frac{1}{2^l}C_l^{(1)}(n_xn_y), \ \ n_x^2=n_y^2=1,\ (n_x)_\mu=\frac{x_\mu}{\sqrt{x^2}},
\label{gegen}
\end{eqnarray}
where  $C_l^{(1)}$ are Gegenbauer polynomials. $\Delta^{(l)}$ is projector on traceless symmetric tensors, such that tensor
\begin{equation*}
\Delta^{(l)}_{\mu_1\dots\mu_l\alpha_1\dots\alpha_l}A_{\alpha_1\dots \alpha_l}
\end{equation*}
is traceless and totally symmetric for an arbitrary tensor $A_{\alpha_1\dots \alpha_l}$,
and
\begin{equation*}
\Delta^{(l)}_{\mu_1\dots\mu_l,\alpha_1\dots\alpha_l}\Delta^{(l)}_{\alpha_1\dots\alpha_l,\nu_1\dots\nu_l}=\Delta^{(l)}_{\mu_1\dots\mu_l,\nu_1\dots\nu_l}. 
\end{equation*}
The integration over spatial coordinates is transformed as
\begin{multline}
\int d^4x_1\ d^4x_2 d^4x_3\ |x_1,x_2,x_3\rangle\langle x_1,x_2,x_3|=\int d^4x\ d^4\xi_1 d^4\xi_2\ |x,\xi_1,\xi_2\rangle\langle x,\xi_1,\xi_2|\\
=\sum_{\mathcal{Q}_1,\mathcal{Q}_2}\frac{1}{r_1^4r_2^4}\int d^4x\left[\int d^4\xi_1 d^4\xi_2\ |x,\xi_1,\xi_2\rangle f_{\mathcal{Q}_1}\left(\frac{\xi_1}{r_1}\right)f_{\mathcal{Q}_2}\left(\frac{\xi_2}{r_2}\right)\right]\left[\int d^4\xi'_1 d^4\xi'_2 f'_{\mathcal{Q}_1}\left(\frac{\xi'_1}{r_1}\right)f'_{\mathcal{Q}_2}\left(\frac{\xi'_2}{r_2}\right)\langle x,\xi'_1,\xi'_2|\right].
\end{multline}
The biorthogonal basis $f,f'$ is suitable for operator
\begin{equation}
\langle x,\xi_1,\xi_2|\mathcal{KS}|y,\xi'_1,\xi'_2\rangle
\end{equation}
because it is regular at $\xi'_1\to 0,\xi'_2\to 0$ and singular at $\xi_1\to 0,\xi_2\to 0$ as a result of gluon propagators $G$.

In order to evaluate feasible estimates for masses of ground-state baryons, it is sufficient to retain only the ground-state functions $\mathcal{Q}=nl=00$. We therefore have to consider only subspace with angular momentum of $1/2$ contained in the direct product of three Dirac spinors. Taking into account only Dirac spinor representations of the Lorentz group from the product, this can be conveniently expressed using projectors
\begin{gather}
P^{\frac12 +}=\sum_{J=S,P,V,A,T}|J\rangle\langle J|,\quad
 \langle J_1|J_2\rangle=\delta_{J_1J_2}.
\end{gather}
The result of projection is well-known if expressed in terms of baryon currents~\cite{Ioffe:1981kw,Chung:1981cc,Shuryak:1981fza,Efimov:1987sa,Grozin:1992td,Groote:1996xb}:
\begin{gather}
\label{baryon_currents_projectors}
\langle S|q_1q_2q_3\rangle=\frac{1}{2}\gamma_5 q_1\left(q_2^TCq_3\right),\\
\langle P|q_1q_2q_3\rangle=\frac{1}{2}q_1\left(q_2^TC\gamma_5 q_3\right),\\
\langle V|q_1q_2q_3\rangle=\frac{1}{4}\gamma_5\gamma_\mu q_1\left(q_2^TC\gamma_\mu q_3\right),\\
\langle A|q_1q_2q_3\rangle=\frac{1}{4}\gamma_\mu q_1\left(q_2^TC\gamma_5\gamma_\mu q_3\right),\\
\langle T|q_1q_2q_3\rangle=\frac{1}{4\sqrt{6}}\sigma_{\mu\nu}\gamma_5 q_1\left(q_2^TC\sigma_{\mu\nu}q_3\right),
\end{gather}
where $C=i\gamma_0\gamma_2$ is charge conjugation matrix, and superscript $T$ denotes transposition.
By appropriate Fierz transformations one can express $p,n,\Sigma,\Xi$ as combination of $T,V$ currents and $\Lambda$ as $S,P,A$ currents, see Table~\ref{table_baryon_currents}.
\begin{table}
\begin{tabular}{|c|c|}
\hline
baryon&currents\\
\hline
$p$&$V_p=\langle V|duu\rangle$, $T_p=\langle T|duu\rangle$\\
\hline
$n$&$V_n=\langle V|udd\rangle$, $T_n=\langle T|udd\rangle$\\
\hline
$\Sigma^-$&$V_{\Sigma^-}=\langle V|sdd\rangle$, $T_{\Sigma^-}=\langle T|sdd\rangle$\\
\hline
$\Sigma^0$&$V_{\Sigma^0}=\frac{1}{\sqrt{2}}\langle V|\left(|sud\rangle+|sdu\rangle\right)$, $T_{\Sigma^0}=\frac{1}{\sqrt{2}}\langle T|\left(|sud\rangle+|sdu\rangle\right)$\\
\hline
$\Sigma^+$&$V_{\Sigma^+}=\langle V|suu\rangle$, $T_{\Sigma^+}=\langle T|suu\rangle$\\
\hline
$\Xi^-$&$V_{\Xi^-}=\langle V|dss\rangle$, $T_{\Xi^-}=\langle T|dss\rangle$\\
\hline
$\Xi^0$&$V_{\Xi^0}=\langle V|uss\rangle$, $T_{\Xi^0}=\langle T|uss\rangle$\\
\hline
$\Lambda$&$S_{\Lambda}=\frac{1}{\sqrt{2}}\langle S|\left(|sud\rangle-|sdu\rangle\right)$, $P_{\Lambda}=\frac{1}{\sqrt{2}}\langle P|\left(|sud\rangle-|sdu\rangle\right)$, $A_{\Lambda}=\frac{1}{\sqrt{2}}\langle A|\left(|sud\rangle-|sdu\rangle\right)$\\
\hline
\end{tabular}
\caption{Spin-flavor basis for baryon currents. Using the transposition properties for gamma matrices in a diquark, one finds that some spin-flavor components are exactly zero~\cite{Chung:1981cc,Shuryak:1981fza}.\label{table_baryon_currents}}
\end{table}

With the basis specified, one can find approximate solutions to Eq.~\eqref{eigenvalue_eq_wilson} in this representation, see the Appendix for explicit evaluation. As it follows from formula~\eqref{completeness_f}, the results do not depend on parameters $r_1,r_2$ when the whole set of basis functions is retained. But this dependence does emerge when only the finite number of functions $f,f'$ is taken into account. Upon solving Eq.~\eqref{eigenvalue_eq_wilson} and extracting the values of parameters $r_1,r_2$ from least-squares fit to the masses of ground-state octet of $1/2^+$ baryons, one finds $r_1\Lambda=2.283,r_2\Lambda=2.133$. Expectedly, the radii $r_i\approx 1\text{fm}$ coincide by the order of magnitude with characteristic sizes of light baryons, e.g. proton charge radius. The values of masses and corresponding currents are shown in Table~\ref{table_numerical_results}.
\begin{table}
\begin{tabular}{|c|c|c|c|}
\hline
&experimental mass, MeV~\cite{ParticleDataGroup:2026mpi}&computed mass, MeV&current\\
\hline
$p$&$938.27208943 \pm 0.00000029$&\multirow{2}{*}{$932$}&\multirow{2}{*}{$0.724\ V_p+0.690\ T_p$}\\
$n$&$939.5654219 \pm 0.0000005$&&\\
\hline
$\Lambda^0$&$1115.683 \pm 0.006$&$1114$&$0.006\ S_\Lambda+0.988\ P_\Lambda-0.153\ A_\Lambda$\\
\hline
$\Sigma^+$&$1189.37 \pm 0.07$&\multirow{3}{*}{$1104$}&\multirow{3}{*}{$0.749\ V_\Sigma+0.662\ T_\Sigma$}\\
$\Sigma^0$&$1192.642 \pm 0.024$&&\\
$\Sigma^-$&$1197.449 \pm 0.029$&&\\
\hline
$\Xi^0$&$1314.86 \pm 0.20$&\multirow{2}{*}{$1420$}&\multirow{2}{*}{$0.759\ V_\Xi+0.651\ T_\Xi$}\\
$\Xi^-$&$1321.71 \pm 0.07$&&\\
\hline
\end{tabular}
\caption{Evaluated masses of ground-state baryons with $r_1\Lambda=2.283,r_2\Lambda=2.133$ and corresponding currents. We employ approximation $m_u=m_d$, so there are four distinct values of masses.\label{table_numerical_results}}
\end{table}
For example, combining Tables~\ref{table_baryon_currents} and~\ref{table_numerical_results}, one finds the proton current
\begin{align}
J_p(p)=&\int d^4x \exp(-ipx)\int d^4\xi_1\int d^4\xi_2 \frac{1}{\sqrt{6}}\varepsilon_{i_1i_2i_3}W_{i_1j_1;i_2j_2;i_3j_3}(x;x_1,x_2,x_3)f'_{00}\left(\frac{\xi_1}{r_1}\right)f'_{00}\left(\frac{\xi_2}{r_2}\right)\times\\
&\times\left\{0.724\times\frac{1}{4}\gamma_5\gamma_\mu d_{j_1}(x_1)\left(u_{j_2}^T(x_2)C\gamma_\mu u_{j_3}(x_3)\right)
+0.690\times \frac{1}{4\sqrt{6}}\sigma_{\mu\nu}\gamma_5 d_{j_1}(x_1)\left(u_{j_2}^TC(x_2)\sigma_{\mu\nu}u_{j_3}(x_3)\right)\right\},
\end{align}
where
\begin{equation}
W_{i_1j_1;i_2j_2;i_3j_3}(x;x_1,x_2,x_3)
=\left[\exp\left(-\frac{i}{2}x_\mu\hat{B}_{\mu\nu}x_{1\nu}\right)\right]_{i_1j_1}\left[\exp\left(-\frac{i}{2}x_\mu\hat{B}_{\mu\nu}x_{2\nu}\right)\right]_{i_2j_2} \left[\exp\left(-\frac{i}{2}x_\mu\hat{B}_{\mu\nu}x_{3\nu}\right)\right]_{i_3j_3},
\end{equation}
the coordinates $x_i$ are given by formula~\eqref{jacobi_coordinates}, the integrals are evaluated in Euclidean space, and the result is continued to Minkowski space. The correlators of $\langle J_\mathcal{Q}\bar{J}_\mathcal{Q}\rangle$ are analytical functions of momentum, so there are no quark production thresholds.

\section{Outline and discussion}
Bound-state poles in three-quark propagators in Abelian (anti-)self-dual gluon background are located, and corresponding approximate values of masses and currents of ground-state baryon octet are found. Confining properties of the vacuum provide that the baryons are stable with respect to decay into free quarks and gluons. Quark masses, background field strength and strong coupling constant constitute the parameters of the model which were extracted from meson spectrum in Ref.~\cite{Nedelko:2016gdk}.

The formalism presented in Sec.~\ref{section_bound-state_formalism} can be extended to describe other baryons, e.g. baryon decuplet and possibly excited states. A thorough treatment would require taking into account more spatial basis functions~\eqref{basis_functions_spatial} and solving Eq.~\eqref{eigenvalue_eq} on the subspace of Poincar\'{e} group representations with specified angular momentum. It is also possible to consider contribution of three-point gluon Green function to kernel~\eqref{the_operator}.

\begin{figure}
\includegraphics[scale=0.6]{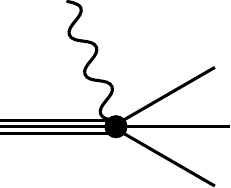}\hspace*{1em}
\includegraphics[scale=0.6]{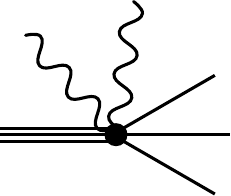}
\caption{Several examples of electromagnetic interactions of baryons due to ``interaction currents''. The vertex with one photon contributes to e.g. charge form factor of baryons, in addition to photon-quark vertices.\label{figure_interaction_currents}}
\end{figure}

The nonlocal currents given in Table~\ref{table_numerical_results} can be used for calculation of the amplitudes involving baryons in the framework developed in Refs.~\cite{Efimov:1995uz,Nedelko:2016gdk} when meson currents and electroweak interactions are included. This would allow to evaluate contributions of three-body  ``interaction currents''~\cite{Terning:1991yt,Gross:1987bu,Woloshyn:1975vg,Bentz:1985uji}, which are necessary for gauge invariance but are not represented as an interaction of gauge boson with quark current, see Fig.~\ref{figure_interaction_currents} for diagrammatic representation. These contributions are often left out of consideration, though in some cases their value is significant (see e.g. Refs.~\cite{Voronin:2025sbs,Voronin:2024ngw}). The nonlocality of baryon currents due to Gaussian exponents coming from Eq.~\eqref{basis_functions_spatial} also appears in the covariant confined quark model~\cite{Branz:2009cd}, but qualitative comparison is hindered by different form of spatial basis functions which are ultimately chosen in a phenomenological manner~\cite{Ivanov:1999pz}.

\appendix
\section{Explicit evaluation of operators}
Let us evaluate operator in momentum representation in Euclidean space~\eqref{the_operator} using the basis and approximations introduced in Section~\ref{section_bound-state_formalism}:
\begin{multline}
\label{WKSW_initial_explicit}
\left[\mathcal{WKSW}^\dagger\right]_{J_1J_2}^{\alpha\beta}(p)=\int d^4x d^4\xi_1d^4\xi_2d^4\xi'_1d^4\xi'_2\exp(-ipx) f_{00}\left(\frac{\xi_1}{r_1}\right)f_{00}\left(\frac{\xi_2}{r_2}\right)J_1^{\alpha;\alpha_1\alpha_2\alpha_3}\frac{1}{\sqrt{6}}\varepsilon_{i_1i_2i_3}\\
\times \left.\left[\langle x_1,x_2,x_3|\mathcal{WKSW}^\dagger|y_1,y_2,y_3\rangle\right]_{i_1j_1;i_2j_2;i_3j_3}^{\alpha_1\beta_1;\alpha_2\beta_2;\alpha_3\beta_3}\frac{1}{\sqrt{6}}\varepsilon_{j_1j_2j_3}J_2^{\dagger\beta;\beta_1\beta_2\beta_3}f'_{00}\left(\frac{\xi'_1}{r_1}\right)f'_{00}\left(\frac{\xi'_2}{r_2}\right)\right|_{y=0},
\end{multline}
where
\begin{multline}
\label{KS_explicit}
\left[\langle x_1,x_2,x_3|\mathcal{WKSW}^\dagger|y_1,y_2,y_3\rangle\right]_{i_1j_1;i_2j_2;i_3j_3}^{\alpha_1\beta_1;\alpha_2\beta_2;\alpha_3\beta_3}=W_{i_1k_1;i_2k_2;i_3k_3}(x;x_1,x_2,x_3)\\
\times\left\{\delta^{(4)}(x_1-y_1)G_{\mu\nu}^{ab}(x_2-x_3)\delta_{i_1k_1}\delta^{\alpha_1\beta_1}\left[t^a\gamma_\mu S(x_2-y_2)\right]_{i_2k_2}^{\alpha_2\beta_2} \left[t^b\gamma_\nu S(x_3-y_3)\right]_{i_3k_3}^{\alpha_3\beta_3}\right.\\
+\delta^{(4)}(x_2-y_2)G_{\mu\nu}^{ab}(x_1-x_3)\left[t^a\gamma_\mu S(x_1-y_1)\right]_{i_1k_1}^{\alpha_1\beta_1}\delta_{i_2k_2}\delta^{\alpha_2\beta_2} \left[t^b\gamma_\nu S(x_3-y_3)\right]_{i_3k_3}^{\alpha_3\beta_3}\\
+\left.\delta^{(4)}(x_3-y_3)G_{\mu\nu}^{ab}(x_1-x_2)\left[t^a\gamma_\mu S(x_1-y_1)\right]_{i_1k_1}^{\alpha_1\beta_1} \left[t^b\gamma_\nu S(x_2-y_2)\right]_{i_2k_2}^{\alpha_2\beta_2}\delta_{i_3k_3}\delta^{\alpha_3\beta_3}\right\}W^\dagger_{k_1j_1;k_2j_2;k_3j_3}(y;y_1,y_2,y_3),
\end{multline}
and $J$ are projectors that appear in formula~\eqref{baryon_currents_projectors}:
\begin{align}
S^{\alpha;\alpha_1\alpha_2\alpha_3}=&\frac{1}{2}\gamma_5^{\alpha\alpha_1}\left(\gamma_4\gamma_2\right)^{\alpha_2\alpha_3},&
S^{\dagger\alpha;\alpha_1\alpha_2\alpha_3}=&\frac{1}{2}\left(\gamma_2\gamma_4\right)^{\alpha_3\alpha_2}\gamma_5^{\alpha_1\alpha},\\
P^{\alpha;\alpha_1\alpha_2\alpha_3}=&\frac{1}{2}\delta^{\alpha\alpha_1}\left(\gamma_4\gamma_2\gamma_5\right)^{\alpha_2\alpha_3},&
P^{\dagger\alpha;\alpha_1\alpha_2\alpha_3}=&\frac{1}{2}\left(\gamma_5\gamma_2\gamma_4\right)^{\alpha_3\alpha_2}\delta^{\alpha_1\alpha},\\
V^{\alpha;\alpha_1\alpha_2\alpha_3}=&\frac{1}{4}\left(\gamma_5\gamma_\mu\right)^{\alpha\alpha_1}\left(\gamma_4\gamma_2\gamma_\mu\right)^{\alpha_2\alpha_3},&
V^{\dagger\alpha;\alpha_1\alpha_2\alpha_3}=&\frac{1}{4}\left(\gamma_\mu\gamma_2\gamma_4\right)^{\alpha_3\alpha_2}\left(\gamma_\mu\gamma_5\right)^{\alpha_1\alpha},\\
A^{\alpha;\alpha_1\alpha_2\alpha_3}=&\frac{1}{4}\gamma_\mu^{\alpha\alpha_1}\left(\gamma_4\gamma_2\gamma_5\gamma_\mu\right)^{\alpha_2\alpha_3},&
A^{\dagger\alpha;\alpha_1\alpha_2\alpha_3}=&\frac{1}{4}\left(\gamma_\mu\gamma_5\gamma_2\gamma_4\right)^{\alpha_3\alpha_2}\gamma_\mu^{\alpha_1\alpha},\\
T^{\alpha;\alpha_1\alpha_2\alpha_3}=&\frac{1}{4\sqrt{6}}\left(\gamma_5\sigma_{\mu\nu}\right)^{\alpha\alpha_1}\left(\gamma_4\gamma_2\sigma_{\mu\nu}\right)^{\alpha_2\alpha_3},&
T^{\dagger\alpha;\alpha_1\alpha_2\alpha_3}=&\frac{1}{4\sqrt{6}}\left(\sigma_{\mu\nu}\gamma_2\gamma_4\right)^{\alpha_3\alpha_2}\left(\sigma_{\mu\nu}\gamma_5\right)^{\alpha_1\alpha}.
\end{align}
Operator~\eqref{KS_explicit} is diagonal in flavor basis given in Table~\ref{table_baryon_currents}, so flavor indices are not shown explicitly but can be easily restored. Now, using identity
\begin{equation}
\exp\left(-X^at^a\right)Y^bt^b\exp\left(X^at^a\right)=t^a\left[\exp\left(-X^bT^b\right)\right]^{ac}Y^c,
\end{equation}
where $T^a$ are $su(3)$ generators in adjoint representation,
and completeness condition for $su(3)$ generators
\begin{equation}
t^a_{i_1j_1} t^a_{i_2j_2}+\frac{1}{6}\delta_{i_1j_1}\delta_{i_2j_2}=\frac{1}{2}\delta_{i_1j_2}\delta_{i_2j_1},
\end{equation}
one finds
\begin{equation}
t^a_{i_1j_1} t^b_{i_2j_2}\left[\exp\left(-\frac{i}{2}x_\mu\breve{B}_{\mu\nu}y_\nu\right)\right]^{ab}=\frac{1}{2}\left[\exp\left(-\frac{i}{2}x_\mu\hat{B}_{\mu\nu}y_\nu\right)\right]_{i_1j_2}\left[\exp\left(\frac{i}{2}x_\mu\hat{B}_{\mu\nu}y_\nu\right)\right]_{i_2j_1}-\frac{1}{6}\delta_{i_1j_1}\delta_{i_2j_2}.
\end{equation}
This representation makes all color matrices in Eq.~\eqref{KS_explicit} diagonal because $\hat{B}$ belongs to the Cartan subalgebra of $su(3)$.

Choosing Weyl representation for gamma matrices, one can conveniently transform the summation over spinor indices into evaluation of traces with the help of relation
\begin{equation}
\gamma_\mu^T=\gamma_4\gamma_2\gamma_\mu \gamma_4\gamma_2.
\end{equation}

Using the identity
\begin{equation}
\frac{1}{x^2}\exp\left(-x^2\right)=\int_0^1\frac{ds}{s^2}\exp\left(-\frac{x^2}{s}\right),
\end{equation}
for $f'_{00}$ and gluon propagator~\eqref{gluon_propagator}, one transforms all spatial integrations into Gaussian ones, which are evaluated analytically. Then one averages over configurations of background field using formulas~\eqref{averaging_over_directions}.

The averaging in color space reduces to permutation of eigenvalues of diagonal color matrices, and therefore is trivial (see Ref.~\cite{Kalloniatis:2003sa}). The rotational symmetry and hence conservation of angular momentum are broken by external gluon field, but they are restored by the above averaging. The resulting expression is an entire function in finite momentum plane, so analytical continuation into Minkowski space is straightforward. 

Free spinor propagator in momentum space can be transformed as
\begin{equation}
\frac{\slashed{p}+M}{p^2-M^2}=\frac{1}{2}\left(1+\frac{\slashed{p}}{\sqrt{p^2}}\right)\frac{1}{\sqrt{p^2}-M}- \frac{1}{2}\left(1-\frac{\slashed{p}}{\sqrt{p^2}}\right)\frac{1}{\sqrt{p^2}+M}.
\end{equation}
Therefore, it is sufficient to consider the expression
\begin{equation}
\frac{1}{2}\left(1+\frac{\slashed{p}}{\sqrt{p^2}}\right)^{\alpha\mu}\left[\mathcal{WKSW}^\dagger\right]_{J_1J_2}^{\mu\beta}(p)=\frac{1}{2}\left(1+\frac{\slashed{p}}{\sqrt{p^2}}\right)^{\alpha\beta}\left[\mathcal{WKSW}^\dagger\right]_{J_1J_2}^{+}(p^2)
\end{equation}
to investigate behavior of series~\eqref{3-particle_propagator_near_pole} near the bound-state pole $p^2=M^2$,
which effectively allows to factor the part with spinor indices. The main ingredients of the above procedure are given by analytical expressions in Eqs.~\eqref{WKSW_initial_explicit}, \eqref{the_operator}, \eqref{gluon_propagator} and~\eqref{quark_propagator}, so calculations can be implemented in a computer algebra system such as FORM~\cite{Davies:2026cci}. The remaining integrals over proper times can be evaluated numerically. Then the location of bound-state pole can be found by solving equation (cf. Eq.~\eqref{eigenvalue_eq_wilson})
\begin{equation}
\left[\mathcal{WKSW}^\dagger\right]_{J_1J_2}^{+}(p^2)e_{J_2}=e_{J_1}
\end{equation}
with respect to $p^2$. The eigenvectors $e_J$ at the bound-state pole which were found by following the steps described above are given in Table~\ref{table_numerical_results}.
\bibliography{references}

\begin{thebibliography}{32}%
\makeatletter
\providecommand \@ifxundefined [1]{%
 \@ifx{#1\undefined}
}%
\providecommand \@ifnum [1]{%
 \ifnum #1\expandafter \@firstoftwo
 \else \expandafter \@secondoftwo
 \fi
}%
\providecommand \@ifx [1]{%
 \ifx #1\expandafter \@firstoftwo
 \else \expandafter \@secondoftwo
 \fi
}%
\providecommand \natexlab [1]{#1}%
\providecommand \enquote  [1]{``#1''}%
\providecommand \bibnamefont  [1]{#1}%
\providecommand \bibfnamefont [1]{#1}%
\providecommand \citenamefont [1]{#1}%
\providecommand \href@noop [0]{\@secondoftwo}%
\providecommand \href [0]{\begingroup \@sanitize@url \@href}%
\providecommand \@href[1]{\@@startlink{#1}\@@href}%
\providecommand \@@href[1]{\endgroup#1\@@endlink}%
\providecommand \@sanitize@url [0]{\catcode `\\12\catcode `\$12\catcode
  `\&12\catcode `\#12\catcode `\^12\catcode `\_12\catcode `\%12\relax}%
\providecommand \@@startlink[1]{}%
\providecommand \@@endlink[0]{}%
\providecommand \url  [0]{\begingroup\@sanitize@url \@url }%
\providecommand \@url [1]{\endgroup\@href {#1}{\urlprefix }}%
\providecommand \urlprefix  [0]{URL }%
\providecommand \Eprint [0]{\href }%
\providecommand \doibase [0]{https://doi.org/}%
\providecommand \selectlanguage [0]{\@gobble}%
\providecommand \bibinfo  [0]{\@secondoftwo}%
\providecommand \bibfield  [0]{\@secondoftwo}%
\providecommand \translation [1]{[#1]}%
\providecommand \BibitemOpen [0]{}%
\providecommand \bibitemStop [0]{}%
\providecommand \bibitemNoStop [0]{.\EOS\space}%
\providecommand \EOS [0]{\spacefactor3000\relax}%
\providecommand \BibitemShut  [1]{\csname bibitem#1\endcsname}%
\let\auto@bib@innerbib\@empty
\bibitem [{\citenamefont {Efimov}\ and\ \citenamefont
  {Nedelko}(1995)}]{Efimov:1995uz}%
  \BibitemOpen
  \bibfield  {author} {\bibinfo {author} {\bibfnamefont {G.~V.}\ \bibnamefont
  {Efimov}}\ and\ \bibinfo {author} {\bibfnamefont {S.~N.}\ \bibnamefont
  {Nedelko}},\ }\bibfield  {title} {\bibinfo {title} {{Nambu--Jona-Lasinio
  model with the homogeneous background gluon field}},\ }\href
  {https://doi.org/10.1103/PhysRevD.51.176} {\bibfield  {journal} {\bibinfo
  {journal} {Phys. Rev.}\ }\textbf {\bibinfo {volume} {D51}},\ \bibinfo {pages}
  {176} (\bibinfo {year} {1995})}\BibitemShut {NoStop}%
\bibitem [{\citenamefont {Burdanov}\ \emph {et~al.}(1996)\citenamefont
  {Burdanov}, \citenamefont {Efimov}, \citenamefont {Nedelko},\ and\
  \citenamefont {Solunin}}]{Burdanov:1996uw}%
  \BibitemOpen
  \bibfield  {author} {\bibinfo {author} {\bibfnamefont {{\relax Ja}.~V.}\
  \bibnamefont {Burdanov}}, \bibinfo {author} {\bibfnamefont {G.~V.}\
  \bibnamefont {Efimov}}, \bibinfo {author} {\bibfnamefont {S.~N.}\
  \bibnamefont {Nedelko}},\ and\ \bibinfo {author} {\bibfnamefont {S.~A.}\
  \bibnamefont {Solunin}},\ }\bibfield  {title} {\bibinfo {title} {{Meson
  masses within the model of induced nonlocal quark currents}},\ }\href
  {https://doi.org/10.1103/PhysRevD.54.4483} {\bibfield  {journal} {\bibinfo
  {journal} {Phys. Rev.}\ }\textbf {\bibinfo {volume} {D54}},\ \bibinfo {pages}
  {4483} (\bibinfo {year} {1996})},\ \Eprint
  {https://arxiv.org/abs/hep-ph/9601344} {arXiv:hep-ph/9601344 [hep-ph]}
  \BibitemShut {NoStop}%
\bibitem [{\citenamefont {Kalloniatis}\ and\ \citenamefont
  {Nedelko}(2004)}]{Kalloniatis:2003sa}%
  \BibitemOpen
  \bibfield  {author} {\bibinfo {author} {\bibfnamefont {A.~C.}\ \bibnamefont
  {Kalloniatis}}\ and\ \bibinfo {author} {\bibfnamefont {S.~N.}\ \bibnamefont
  {Nedelko}},\ }\bibfield  {title} {\bibinfo {title} {{Realization of chiral
  symmetry in the domain model of QCD}},\ }\href
  {https://doi.org/10.1103/PhysRevD.69.074029} {\bibfield  {journal} {\bibinfo
  {journal} {Phys. Rev. D}\ }\textbf {\bibinfo {volume} {69}},\ \bibinfo
  {pages} {074029} (\bibinfo {year} {2004})},\ \bibinfo {note} {[Erratum:
  Phys.Rev.D 70, 119903 (2004)]},\ \Eprint
  {https://arxiv.org/abs/hep-ph/0311357} {arXiv:hep-ph/0311357} \BibitemShut
  {NoStop}%
\bibitem [{\citenamefont {Nedelko}\ and\ \citenamefont
  {Voronin}(2016)}]{Nedelko:2016gdk}%
  \BibitemOpen
  \bibfield  {author} {\bibinfo {author} {\bibfnamefont {S.~N.}\ \bibnamefont
  {Nedelko}}\ and\ \bibinfo {author} {\bibfnamefont {V.~E.}\ \bibnamefont
  {Voronin}},\ }\bibfield  {title} {\bibinfo {title} {{Regge spectra of excited
  mesons, harmonic confinement and QCD vacuum structure}},\ }\href
  {https://doi.org/10.1103/PhysRevD.93.094010} {\bibfield  {journal} {\bibinfo
  {journal} {Phys. Rev. D}\ }\textbf {\bibinfo {volume} {93}},\ \bibinfo
  {pages} {094010} (\bibinfo {year} {2016})},\ \Eprint
  {https://arxiv.org/abs/1603.01447} {arXiv:1603.01447 [hep-ph]} \BibitemShut
  {NoStop}%
\bibitem [{\citenamefont {Leutwyler}(1980)}]{Leutwyler:1980ev}%
  \BibitemOpen
  \bibfield  {author} {\bibinfo {author} {\bibfnamefont {H.}~\bibnamefont
  {Leutwyler}},\ }\bibfield  {title} {\bibinfo {title} {{Vacuum fluctuations
  surrounding soft gluon fields}},\ }\href
  {https://doi.org/10.1016/0370-2693(80)90234-8} {\bibfield  {journal}
  {\bibinfo  {journal} {Phys. Lett. B}\ }\textbf {\bibinfo {volume} {96}},\
  \bibinfo {pages} {154} (\bibinfo {year} {1980})}\BibitemShut {NoStop}%
\bibitem [{\citenamefont {Voronin}(2024)}]{Voronin:2024ngw}%
  \BibitemOpen
  \bibfield  {author} {\bibinfo {author} {\bibfnamefont {V.}~\bibnamefont
  {Voronin}},\ }\bibfield  {title} {\bibinfo {title} {{Leptonic and
  semileptonic decays of mesons in the domain model of the QCD vacuum}},\
  }\href {https://doi.org/10.1103/PhysRevD.110.014040} {\bibfield  {journal}
  {\bibinfo  {journal} {Phys. Rev. D}\ }\textbf {\bibinfo {volume} {110}},\
  \bibinfo {pages} {014040} (\bibinfo {year} {2024})},\ \Eprint
  {https://arxiv.org/abs/2404.07695} {arXiv:2404.07695 [hep-ph]} \BibitemShut
  {NoStop}%
\bibitem [{\citenamefont {Efimov}\ and\ \citenamefont
  {Ganbold}(2002)}]{Efimov:2001ng}%
  \BibitemOpen
  \bibfield  {author} {\bibinfo {author} {\bibfnamefont {G.~V.}\ \bibnamefont
  {Efimov}}\ and\ \bibinfo {author} {\bibfnamefont {G.}~\bibnamefont
  {Ganbold}},\ }\bibfield  {title} {\bibinfo {title} {{Meson spectrum and
  analytic confinement}},\ }\href {https://doi.org/10.1103/PhysRevD.65.054012}
  {\bibfield  {journal} {\bibinfo  {journal} {Phys. Rev. D}\ }\textbf {\bibinfo
  {volume} {65}},\ \bibinfo {pages} {054012} (\bibinfo {year} {2002})},\
  \Eprint {https://arxiv.org/abs/hep-ph/0103101} {arXiv:hep-ph/0103101}
  \BibitemShut {NoStop}%
\bibitem [{\citenamefont {Faddeev}(1961)}]{Faddeev:1960su}%
  \BibitemOpen
  \bibfield  {author} {\bibinfo {author} {\bibfnamefont {L.~D.}\ \bibnamefont
  {Faddeev}},\ }\bibfield  {title} {\bibinfo {title} {{Scattering Theory for a
  Three-Particle System}},\ }\href@noop {} {\bibfield  {journal} {\bibinfo
  {journal} {Sov. Phys. JETP}\ }\textbf {\bibinfo {volume} {12}},\ \bibinfo
  {pages} {1014} (\bibinfo {year} {1961})}\BibitemShut {NoStop}%
\bibitem [{\citenamefont {Taylor}(1966)}]{Taylor:1966zza}%
  \BibitemOpen
  \bibfield  {author} {\bibinfo {author} {\bibfnamefont {J.~G.}\ \bibnamefont
  {Taylor}},\ }\bibfield  {title} {\bibinfo {title} {{Relativistic
  Three-Particle Equations. I}},\ }\href
  {https://doi.org/10.1103/PhysRev.150.1321} {\bibfield  {journal} {\bibinfo
  {journal} {Phys. Rev.}\ }\textbf {\bibinfo {volume} {150}},\ \bibinfo {pages}
  {1321} (\bibinfo {year} {1966})}\BibitemShut {NoStop}%
\bibitem [{\citenamefont {Eichmann}\ \emph {et~al.}(2010)\citenamefont
  {Eichmann}, \citenamefont {Alkofer}, \citenamefont {Krassnigg},\ and\
  \citenamefont {Nicmorus}}]{Eichmann:2009qa}%
  \BibitemOpen
  \bibfield  {author} {\bibinfo {author} {\bibfnamefont {G.}~\bibnamefont
  {Eichmann}}, \bibinfo {author} {\bibfnamefont {R.}~\bibnamefont {Alkofer}},
  \bibinfo {author} {\bibfnamefont {A.}~\bibnamefont {Krassnigg}},\ and\
  \bibinfo {author} {\bibfnamefont {D.}~\bibnamefont {Nicmorus}},\ }\bibfield
  {title} {\bibinfo {title} {{Nucleon mass from a covariant three-quark Faddeev
  equation}},\ }\href {https://doi.org/10.1103/PhysRevLett.104.201601}
  {\bibfield  {journal} {\bibinfo  {journal} {Phys. Rev. Lett.}\ }\textbf
  {\bibinfo {volume} {104}},\ \bibinfo {pages} {201601} (\bibinfo {year}
  {2010})},\ \Eprint {https://arxiv.org/abs/0912.2246} {arXiv:0912.2246
  [hep-ph]} \BibitemShut {NoStop}%
\bibitem [{\citenamefont {B{\"o}hm}\ and\ \citenamefont
  {Meyer}(1979)}]{Boehm:1976ya}%
  \BibitemOpen
  \bibfield  {author} {\bibinfo {author} {\bibfnamefont {M.}~\bibnamefont
  {B{\"o}hm}}\ and\ \bibinfo {author} {\bibfnamefont {R.~F.}\ \bibnamefont
  {Meyer}},\ }\bibfield  {title} {\bibinfo {title} {{Saturation of Confining
  Forces in a Relativistic Quark Model for the Baryons}},\ }\href
  {https://doi.org/10.1016/0003-4916(79)90395-6} {\bibfield  {journal}
  {\bibinfo  {journal} {Annals Phys.}\ }\textbf {\bibinfo {volume} {120}},\
  \bibinfo {pages} {360} (\bibinfo {year} {1979})}\BibitemShut {NoStop}%
\bibitem [{\citenamefont {Loring}\ \emph {et~al.}(2001)\citenamefont {Loring},
  \citenamefont {Kretzschmar}, \citenamefont {Metsch},\ and\ \citenamefont
  {Petry}}]{Loring:2001kv}%
  \BibitemOpen
  \bibfield  {author} {\bibinfo {author} {\bibfnamefont {U.}~\bibnamefont
  {Loring}}, \bibinfo {author} {\bibfnamefont {K.}~\bibnamefont {Kretzschmar}},
  \bibinfo {author} {\bibfnamefont {B.~C.}\ \bibnamefont {Metsch}},\ and\
  \bibinfo {author} {\bibfnamefont {H.~R.}\ \bibnamefont {Petry}},\ }\bibfield
  {title} {\bibinfo {title} {{Relativistic quark models of baryons with
  instantaneous forces: Theoretical background}},\ }\href
  {https://doi.org/10.1007/s100500170117} {\bibfield  {journal} {\bibinfo
  {journal} {Eur. Phys. J. A}\ }\textbf {\bibinfo {volume} {10}},\ \bibinfo
  {pages} {309} (\bibinfo {year} {2001})},\ \Eprint
  {https://arxiv.org/abs/hep-ph/0103287} {arXiv:hep-ph/0103287} \BibitemShut
  {NoStop}%
\bibitem [{\citenamefont {Carimalo}(1993)}]{Carimalo:1993}%
  \BibitemOpen
  \bibfield  {author} {\bibinfo {author} {\bibfnamefont {C.}~\bibnamefont
  {Carimalo}},\ }\bibfield  {title} {\bibinfo {title} {On the spinor structure
  of the proton wave function},\ }\href {https://doi.org/10.1063/1.530334}
  {\bibfield  {journal} {\bibinfo  {journal} {Journal of Mathematical Physics}\
  }\textbf {\bibinfo {volume} {34}},\ \bibinfo {pages} {4930} (\bibinfo {year}
  {1993})}\BibitemShut {NoStop}%
\bibitem [{\citenamefont {Ahlig}\ \emph {et~al.}(2001)\citenamefont {Ahlig},
  \citenamefont {Alkofer}, \citenamefont {Fischer}, \citenamefont {Oettel},
  \citenamefont {Reinhardt},\ and\ \citenamefont {Weigel}}]{Ahlig:2000qu}%
  \BibitemOpen
  \bibfield  {author} {\bibinfo {author} {\bibfnamefont {S.}~\bibnamefont
  {Ahlig}}, \bibinfo {author} {\bibfnamefont {R.}~\bibnamefont {Alkofer}},
  \bibinfo {author} {\bibfnamefont {C.~S.}\ \bibnamefont {Fischer}}, \bibinfo
  {author} {\bibfnamefont {M.}~\bibnamefont {Oettel}}, \bibinfo {author}
  {\bibfnamefont {H.}~\bibnamefont {Reinhardt}},\ and\ \bibinfo {author}
  {\bibfnamefont {H.}~\bibnamefont {Weigel}},\ }\bibfield  {title} {\bibinfo
  {title} {{Production processes as a tool to study parameterizations of quark
  confinement}},\ }\href {https://doi.org/10.1103/PhysRevD.64.014004}
  {\bibfield  {journal} {\bibinfo  {journal} {Phys. Rev. D}\ }\textbf {\bibinfo
  {volume} {64}},\ \bibinfo {pages} {014004} (\bibinfo {year} {2001})},\
  \Eprint {https://arxiv.org/abs/hep-ph/0012282} {arXiv:hep-ph/0012282}
  \BibitemShut {NoStop}%
\bibitem [{\citenamefont {Voronin}(2026{\natexlab{a}})}]{Voronin:2026tbv}%
  \BibitemOpen
  \bibfield  {author} {\bibinfo {author} {\bibfnamefont {V.}~\bibnamefont
  {Voronin}},\ }\bibfield  {title} {\bibinfo {title} {{Liberation of Dynamical
  Quarks at High Temperature}},\ }\href
  {https://doi.org/10.1134/S154747712670086X} {\bibfield  {journal} {\bibinfo
  {journal} {Phys. Part. Nucl. Lett.}\ }\textbf {\bibinfo {volume} {23}},\
  \bibinfo {pages} {732} (\bibinfo {year} {2026}{\natexlab{a}})},\ \Eprint
  {https://arxiv.org/abs/2601.17853} {arXiv:2601.17853 [hep-ph]} \BibitemShut
  {NoStop}%
\bibitem [{\citenamefont {Badalian}\ and\ \citenamefont
  {Kuzmenko}(2001)}]{Badalian:2001by}%
  \BibitemOpen
  \bibfield  {author} {\bibinfo {author} {\bibfnamefont {A.~M.}\ \bibnamefont
  {Badalian}}\ and\ \bibinfo {author} {\bibfnamefont {D.~S.}\ \bibnamefont
  {Kuzmenko}},\ }\bibfield  {title} {\bibinfo {title} {{Freezing of QCD
  coupling alpha(s) affects the short distance static potential}},\ }\href
  {https://doi.org/10.1103/PhysRevD.65.016004} {\bibfield  {journal} {\bibinfo
  {journal} {Phys. Rev. D}\ }\textbf {\bibinfo {volume} {65}},\ \bibinfo
  {pages} {016004} (\bibinfo {year} {2001})},\ \Eprint
  {https://arxiv.org/abs/hep-ph/0104097} {arXiv:hep-ph/0104097} \BibitemShut
  {NoStop}%
\bibitem [{\citenamefont {Ehrentraut}\ and\ \citenamefont
  {Muschik}(1998)}]{Ehrentraut:1998}%
  \BibitemOpen
  \bibfield  {author} {\bibinfo {author} {\bibfnamefont {H.}~\bibnamefont
  {Ehrentraut}}\ and\ \bibinfo {author} {\bibfnamefont {W.}~\bibnamefont
  {Muschik}},\ }\bibfield  {title} {\bibinfo {title} {On symmetric irreducible
  tensors in d-dimensions},\ }\href {https://doi.org/10.1007/s007770050048}
  {\bibfield  {journal} {\bibinfo  {journal} {ARI - An International Journal
  for Physical and Engineering Sciences}\ }\textbf {\bibinfo {volume} {51}},\
  \bibinfo {pages} {149} (\bibinfo {year} {1998})}\BibitemShut {NoStop}%
\bibitem [{\citenamefont {Ioffe}(1981)}]{Ioffe:1981kw}%
  \BibitemOpen
  \bibfield  {author} {\bibinfo {author} {\bibfnamefont {B.~L.}\ \bibnamefont
  {Ioffe}},\ }\bibfield  {title} {\bibinfo {title} {{Calculation of Baryon
  Masses in Quantum Chromodynamics}},\ }\href
  {https://doi.org/10.1016/0550-3213(81)90259-5} {\bibfield  {journal}
  {\bibinfo  {journal} {Nucl. Phys. B}\ }\textbf {\bibinfo {volume} {188}},\
  \bibinfo {pages} {317} (\bibinfo {year} {1981})},\ \bibinfo {note} {[Erratum:
  Nucl.Phys.B 191, 591--592 (1981)]}\BibitemShut {NoStop}%
\bibitem [{\citenamefont {Chung}\ \emph {et~al.}(1982)\citenamefont {Chung},
  \citenamefont {Dosch}, \citenamefont {Kremer},\ and\ \citenamefont
  {Schall}}]{Chung:1981cc}%
  \BibitemOpen
  \bibfield  {author} {\bibinfo {author} {\bibfnamefont {Y.}~\bibnamefont
  {Chung}}, \bibinfo {author} {\bibfnamefont {H.~G.}\ \bibnamefont {Dosch}},
  \bibinfo {author} {\bibfnamefont {M.}~\bibnamefont {Kremer}},\ and\ \bibinfo
  {author} {\bibfnamefont {D.}~\bibnamefont {Schall}},\ }\bibfield  {title}
  {\bibinfo {title} {{Baryon Sum Rules and Chiral Symmetry Breaking}},\ }\href
  {https://doi.org/10.1016/0550-3213(82)90154-7} {\bibfield  {journal}
  {\bibinfo  {journal} {Nucl. Phys. B}\ }\textbf {\bibinfo {volume} {197}},\
  \bibinfo {pages} {55} (\bibinfo {year} {1982})}\BibitemShut {NoStop}%
\bibitem [{\citenamefont {Shuryak}(1982)}]{Shuryak:1981fza}%
  \BibitemOpen
  \bibfield  {author} {\bibinfo {author} {\bibfnamefont {E.~V.}\ \bibnamefont
  {Shuryak}},\ }\bibfield  {title} {\bibinfo {title} {{Hadrons Containing a
  Heavy Quark and QCD Sum Rules}},\ }\href
  {https://doi.org/10.1016/0550-3213(82)90546-6} {\bibfield  {journal}
  {\bibinfo  {journal} {Nucl. Phys. B}\ }\textbf {\bibinfo {volume} {198}},\
  \bibinfo {pages} {83} (\bibinfo {year} {1982})}\BibitemShut {NoStop}%
\bibitem [{\citenamefont {Efimov}\ \emph {et~al.}(1989)\citenamefont {Efimov},
  \citenamefont {Ivanov},\ and\ \citenamefont {Lyubovitskij}}]{Efimov:1987sa}%
  \BibitemOpen
  \bibfield  {author} {\bibinfo {author} {\bibfnamefont {G.~V.}\ \bibnamefont
  {Efimov}}, \bibinfo {author} {\bibfnamefont {M.~A.}\ \bibnamefont {Ivanov}},\
  and\ \bibinfo {author} {\bibfnamefont {V.~E.}\ \bibnamefont {Lyubovitskij}},\
  }\bibfield  {title} {\bibinfo {title} {{Strong nucleon and $\Delta$-isobar
  form factors in quark confinement model}},\ }\href
  {https://doi.org/10.1007/BF01076281} {\bibfield  {journal} {\bibinfo
  {journal} {Few Body Syst.}\ }\textbf {\bibinfo {volume} {6}},\ \bibinfo
  {pages} {17} (\bibinfo {year} {1989})}\BibitemShut {NoStop}%
\bibitem [{\citenamefont {Grozin}\ and\ \citenamefont
  {Yakovlev}(1992)}]{Grozin:1992td}%
  \BibitemOpen
  \bibfield  {author} {\bibinfo {author} {\bibfnamefont {A.~G.}\ \bibnamefont
  {Grozin}}\ and\ \bibinfo {author} {\bibfnamefont {O.~I.}\ \bibnamefont
  {Yakovlev}},\ }\bibfield  {title} {\bibinfo {title} {{Baryonic currents and
  their correlators in the heavy quark effective theory}},\ }\href
  {https://doi.org/10.1016/0370-2693(92)91462-I} {\bibfield  {journal}
  {\bibinfo  {journal} {Phys. Lett. B}\ }\textbf {\bibinfo {volume} {285}},\
  \bibinfo {pages} {254} (\bibinfo {year} {1992})},\ \Eprint
  {https://arxiv.org/abs/hep-ph/9908364} {arXiv:hep-ph/9908364} \BibitemShut
  {NoStop}%
\bibitem [{\citenamefont {Groote}\ \emph {et~al.}(1996)\citenamefont {Groote},
  \citenamefont {Korner},\ and\ \citenamefont {Yakovlev}}]{Groote:1996xb}%
  \BibitemOpen
  \bibfield  {author} {\bibinfo {author} {\bibfnamefont {S.}~\bibnamefont
  {Groote}}, \bibinfo {author} {\bibfnamefont {J.~G.}\ \bibnamefont {Korner}},\
  and\ \bibinfo {author} {\bibfnamefont {O.~I.}\ \bibnamefont {Yakovlev}},\
  }\bibfield  {title} {\bibinfo {title} {{Two loop anomalous dimensions of
  heavy baryon currents in heavy quark effective theory}},\ }\href
  {https://doi.org/10.1103/PhysRevD.54.3447} {\bibfield  {journal} {\bibinfo
  {journal} {Phys. Rev. D}\ }\textbf {\bibinfo {volume} {54}},\ \bibinfo
  {pages} {3447} (\bibinfo {year} {1996})},\ \Eprint
  {https://arxiv.org/abs/hep-ph/9604349} {arXiv:hep-ph/9604349} \BibitemShut
  {NoStop}%
\bibitem [{\citenamefont {Takahashi}\ \emph {et~al.}(2026)\citenamefont
  {Takahashi} \emph {et~al.}}]{ParticleDataGroup:2026mpi}%
  \BibitemOpen
  \bibfield  {author} {\bibinfo {author} {\bibfnamefont {F.}~\bibnamefont
  {Takahashi}} \emph {et~al.} (\bibinfo {collaboration} {Particle Data
  Group}),\ }\bibfield  {title} {\bibinfo {title} {{Review of Particle
  Physics}},\ }\href {https://doi.org/10.1142/s0217751x26300115} {\bibfield
  {journal} {\bibinfo  {journal} {Int. J. Mod. Phys. A}\ }\textbf {\bibinfo
  {volume} {41}},\ \bibinfo {pages} {2630011} (\bibinfo {year}
  {2026})}\BibitemShut {NoStop}%
\bibitem [{\citenamefont {Terning}(1991)}]{Terning:1991yt}%
  \BibitemOpen
  \bibfield  {author} {\bibinfo {author} {\bibfnamefont {J.}~\bibnamefont
  {Terning}},\ }\bibfield  {title} {\bibinfo {title} {{Gauging nonlocal
  Lagrangians}},\ }\href {https://doi.org/10.1103/PhysRevD.44.887} {\bibfield
  {journal} {\bibinfo  {journal} {Phys. Rev. D}\ }\textbf {\bibinfo {volume}
  {44}},\ \bibinfo {pages} {887} (\bibinfo {year} {1991})}\BibitemShut
  {NoStop}%
\bibitem [{\citenamefont {Gross}\ and\ \citenamefont
  {Riska}(1987)}]{Gross:1987bu}%
  \BibitemOpen
  \bibfield  {author} {\bibinfo {author} {\bibfnamefont {F.}~\bibnamefont
  {Gross}}\ and\ \bibinfo {author} {\bibfnamefont {D.~O.}\ \bibnamefont
  {Riska}},\ }\bibfield  {title} {\bibinfo {title} {{Current conservation and
  interaction currents in relativistic meson theories}},\ }\href
  {https://doi.org/10.1103/PhysRevC.36.1928} {\bibfield  {journal} {\bibinfo
  {journal} {Phys. Rev. C}\ }\textbf {\bibinfo {volume} {36}},\ \bibinfo
  {pages} {1928} (\bibinfo {year} {1987})}\BibitemShut {NoStop}%
\bibitem [{\citenamefont {Woloshyn}(1975)}]{Woloshyn:1975vg}%
  \BibitemOpen
  \bibfield  {author} {\bibinfo {author} {\bibfnamefont {R.~M.}\ \bibnamefont
  {Woloshyn}},\ }\bibfield  {title} {\bibinfo {title} {{Relativistic effects in
  bound-state form factors}},\ }\href {https://doi.org/10.1103/PhysRevC.12.901}
  {\bibfield  {journal} {\bibinfo  {journal} {Phys. Rev. C}\ }\textbf {\bibinfo
  {volume} {12}},\ \bibinfo {pages} {901} (\bibinfo {year} {1975})}\BibitemShut
  {NoStop}%
\bibitem [{\citenamefont {Bentz}(1985)}]{Bentz:1985uji}%
  \BibitemOpen
  \bibfield  {author} {\bibinfo {author} {\bibfnamefont {W.}~\bibnamefont
  {Bentz}},\ }\bibfield  {title} {\bibinfo {title} {{Two-body Ward
  identities}},\ }\href {https://doi.org/10.1016/0375-9474(85)90637-2}
  {\bibfield  {journal} {\bibinfo  {journal} {Nucl. Phys. A}\ }\textbf
  {\bibinfo {volume} {446}},\ \bibinfo {pages} {678} (\bibinfo {year}
  {1985})}\BibitemShut {NoStop}%
\bibitem [{\citenamefont {Voronin}(2026{\natexlab{b}})}]{Voronin:2025sbs}%
  \BibitemOpen
  \bibfield  {author} {\bibinfo {author} {\bibfnamefont {V.}~\bibnamefont
  {Voronin}},\ }\bibfield  {title} {\bibinfo {title} {{Gravitational form
  Factors of Pion in a Nonlocal Quark Model}},\ }\href
  {https://doi.org/10.1134/S1547477125702048} {\bibfield  {journal} {\bibinfo
  {journal} {Phys. Part. Nucl. Lett.}\ }\textbf {\bibinfo {volume} {23}},\
  \bibinfo {pages} {147} (\bibinfo {year} {2026}{\natexlab{b}})},\ \Eprint
  {https://arxiv.org/abs/2507.06025} {arXiv:2507.06025 [hep-ph]} \BibitemShut
  {NoStop}%
\bibitem [{\citenamefont {Branz}\ \emph {et~al.}(2010)\citenamefont {Branz},
  \citenamefont {Faessler}, \citenamefont {Gutsche}, \citenamefont {Ivanov},
  \citenamefont {Korner},\ and\ \citenamefont {Lyubovitskij}}]{Branz:2009cd}%
  \BibitemOpen
  \bibfield  {author} {\bibinfo {author} {\bibfnamefont {T.}~\bibnamefont
  {Branz}}, \bibinfo {author} {\bibfnamefont {A.}~\bibnamefont {Faessler}},
  \bibinfo {author} {\bibfnamefont {T.}~\bibnamefont {Gutsche}}, \bibinfo
  {author} {\bibfnamefont {M.~A.}\ \bibnamefont {Ivanov}}, \bibinfo {author}
  {\bibfnamefont {J.~G.}\ \bibnamefont {Korner}},\ and\ \bibinfo {author}
  {\bibfnamefont {V.~E.}\ \bibnamefont {Lyubovitskij}},\ }\bibfield  {title}
  {\bibinfo {title} {{Relativistic constituent quark model with infrared
  confinement}},\ }\href {https://doi.org/10.1103/PhysRevD.81.034010}
  {\bibfield  {journal} {\bibinfo  {journal} {Phys. Rev. D}\ }\textbf {\bibinfo
  {volume} {81}},\ \bibinfo {pages} {034010} (\bibinfo {year} {2010})},\
  \Eprint {https://arxiv.org/abs/0912.3710} {arXiv:0912.3710 [hep-ph]}
  \BibitemShut {NoStop}%
\bibitem [{\citenamefont {Ivanov}\ \emph {et~al.}(2000)\citenamefont {Ivanov},
  \citenamefont {Korner}, \citenamefont {Lyubovitskij}, \citenamefont
  {Pisarev},\ and\ \citenamefont {Rusetsky}}]{Ivanov:1999pz}%
  \BibitemOpen
  \bibfield  {author} {\bibinfo {author} {\bibfnamefont {M.~A.}\ \bibnamefont
  {Ivanov}}, \bibinfo {author} {\bibfnamefont {J.~G.}\ \bibnamefont {Korner}},
  \bibinfo {author} {\bibfnamefont {V.~E.}\ \bibnamefont {Lyubovitskij}},
  \bibinfo {author} {\bibfnamefont {M.~A.}\ \bibnamefont {Pisarev}},\ and\
  \bibinfo {author} {\bibfnamefont {A.~G.}\ \bibnamefont {Rusetsky}},\
  }\bibfield  {title} {\bibinfo {title} {{On the choice of heavy baryon
  currents in the relativistic three quark model}},\ }\href
  {https://doi.org/10.1103/PhysRevD.61.114010} {\bibfield  {journal} {\bibinfo
  {journal} {Phys. Rev. D}\ }\textbf {\bibinfo {volume} {61}},\ \bibinfo
  {pages} {114010} (\bibinfo {year} {2000})},\ \Eprint
  {https://arxiv.org/abs/hep-ph/9911425} {arXiv:hep-ph/9911425} \BibitemShut
  {NoStop}%
\bibitem [{\citenamefont {Davies}\ \emph {et~al.}(2026)\citenamefont {Davies},
  \citenamefont {Kaneko}, \citenamefont {Marinissen}, \citenamefont {Ueda},\
  and\ \citenamefont {Vermaseren}}]{Davies:2026cci}%
  \BibitemOpen
  \bibfield  {author} {\bibinfo {author} {\bibfnamefont {J.}~\bibnamefont
  {Davies}}, \bibinfo {author} {\bibfnamefont {T.}~\bibnamefont {Kaneko}},
  \bibinfo {author} {\bibfnamefont {C.}~\bibnamefont {Marinissen}}, \bibinfo
  {author} {\bibfnamefont {T.}~\bibnamefont {Ueda}},\ and\ \bibinfo {author}
  {\bibfnamefont {J.~A.~M.}\ \bibnamefont {Vermaseren}},\ }\bibfield  {title}
  {\bibinfo {title} {{FORM Version 5.0}},\ }\Eprint
  {https://arxiv.org/abs/2601.19982} {arXiv:2601.19982 [hep-ph]}  (\bibinfo
  {year} {2026})\BibitemShut {NoStop}%
\end{thebibliography}%
\end{document}